\documentclass[aps,prl,reprint,longbibliography,superscriptaddress,nofootinbib,amsmath,amssymb]{revtex4-2}
\usepackage[T1]{fontenc}
\usepackage{lmodern,microtype,tikz,booktabs,graphicx}
\usetikzlibrary{decorations.pathmorphing}
\usepackage[colorlinks=true,allcolors=teal!55!black]{hyperref}
\newcommand{\Li}{\operatorname{Li}}

\newcommand{\eps}{\epsilon}

\newcommand{\ord}{\mathcal O}
\newcommand{\cusp}{\mathrm{cusp}}

\definecolor{sea}{HTML}{006D78}
\definecolor{gold}{HTML}{CC6728}
\definecolor{ink}{HTML}{24374D}
\newcommand{\dd}{\mathrm d}

\newcommand{\MS}{\overline{\mathrm{MS}}}

\newcommand{\T}{\mathcal T}

\usepackage{bm}

\begin{document}
\title{Three-Loop Tripole Correlations in the Soft Anomalous Dimension of Massive Partons}
\author{Cong-Hao Qin}
\email{qinconghao@sjtu.edu.cn}
\affiliation{School of Physics and Astronomy, Shanghai Jiao Tong University, Shanghai 200240, China}
\author{Tianya Xia}
\email{xiatianya@sjtu.edu.cn}
\affiliation{School of Physics and Astronomy, Shanghai Jiao Tong University, Shanghai 200240, China}
\author{Kai Yan}
\email{yan.kai@sjtu.edu.cn}
\affiliation{School of Physics and Astronomy, Shanghai Jiao Tong University, Shanghai 200240, China}
\affiliation{Key Laboratory for Particle Astrophysics and Cosmology (MOE), Shanghai 200240, China}
\author{Li Lin Yang}
\email{yanglilin@zju.edu.cn}
\affiliation{Zhejiang Institute of Modern Physics, School of Physics, Zhejiang University, Hangzhou 310027, China}
\begin{abstract}
We determine the three-loop tripole correlations in QCD and $\mathcal N=4$ super Yang--Mills theory, completing the soft anomalous dimension for three-parton amplitudes with arbitrary masses. The entire matter dependence is encoded in a constant multiplying the two-loop tripole, while all weight-five polylogarithmic contributions are inherited from supersymmetric Wilson lines~\cite{partI}. The factorization into single-angle functions persists in the antisymmetric tripole, whereas the symmetric tripole requires a twofold integral with a K3 kernel. For two massive partons, we obtain a closed-form result in ordinary and elliptic multiple polylogarithms, with elliptic contributions surviving in the universal infrared poles of $Q\bar Qg$ amplitudes.
\end{abstract}
\maketitle
\raggedbottom
\setlength{\abovedisplayskip}{6pt plus 2pt minus 2pt}
\setlength{\belowdisplayskip}{6pt plus 2pt minus 2pt}

\section{Introduction}

The infrared (IR) singularities of gauge-theory scattering amplitudes are governed by collinear and soft anomalous dimensions. The collinear anomalous dimension is associated with each massless external parton. It is diagonal in color space and has no kinematic dependence~\cite{Sen:1981sd, Magnea:1990zb, Moch:2005id, Moch:2005tm, Cachazo:2007ad, Dixon:2008gr, Baikov:2009bg, Gehrmann:2010ue, Feige:2014wja, Boels:2017ftb, Dixon:2017nat, Falcioni:2019nxk, vonManteuffel:2020vjv, Agarwal:2021zft, Lee:2022nhh}. The soft anomalous dimension, on the other hand, is a matrix in color space and has complicated kinematic dependence~\cite{Sen:1982bt, Korchemsky:1987wg, Korchemsky:1991zp, Korchemskaya:1994qp, Kidonakis:1997gm, Kidonakis:1998nf,Catani:1998bh, Catani:2000ef, Sterman:2002qn, Aybat:2006mz,Aybat:2006wq, Mitov:2006xs, Becher:2009cu, Gardi:2009qi,Becher:2009qa, Becher:2009kw, Mitov:2009sv, Ferroglia:2009ep, Ferroglia:2009ii, Dixon:2009gx, Dixon:2009ur, Kidonakis:2009ev, Gardi:2010rn, Mitov:2010xw, Chien:2011wz, Gardi:2011yz, Ahrens:2012qz, Gardi:2013ita,Gardi:2013saa, Falcioni:2014pka, Grozin:2015kna, Almelid:2015jia, Almelid:2017qju, Becher:2019avh, Henn:2019swt, Agarwal:2021ais, Falcioni:2021buo, Gardi:2021gzz, Liu:2022elt, Henn:2023pqn, Gardi:2025ule, Gardi:2025lws,Gardi:2026zxs, He:2026syr}. It reveals how soft radiation correlates the color charges and momentum directions of hard partons. The evolution governed by this matrix underlies the resummation of large logarithms generated by soft gluon radiation in quantum chromodynamics (QCD). It also allows us to predict and subtract the infrared poles of scattering amplitudes, which is essential in precision perturbative calculations of collider processes. In particular, the next-to-next-to-next-to-leading order (N$^3$LO) calculations require the three-loop soft anomalous dimension. While it is known for massless scattering amplitudes~\cite{Almelid:2015jia, Almelid:2017qju}, its generalization to processes involving massive partons remains incomplete~\cite{Gardi:2021gzz, Liu:2022elt, Henn:2023pqn, Gardi:2025ule, Gardi:2025lws}.

To explore the relation between QCD and $\mathcal{N}=4$ super Yang--Mills (SYM) theory, we introduce a scalar-coupling parameter $\eta$ in the Wilson-line operator:
\begin{equation}
Y_i(\eta)=\mathcal{P} \exp \left[ ig \int_0^\infty \dd t \left( v_i \cdot A^a - i \, \eta \, s_i \cdot \varphi^a \right) T_i^a \right] ,
\label{eq:WilsonLine}
\end{equation}
Here $v_i^2=1$, and $s_i$ is a unit vector in scalar space. The choices $\eta=0$ and $\eta=1$ correspond to ordinary and locally supersymmetric Wilson lines, respectively. We focus on ordinary Wilson lines in QCD and SYM and compare with the supersymmetric result of the companion \emph{Letter}~\cite{partI} at orthogonal scalar orientations ($s_i\cdot s_j=0$ for $i\ne j$).

We will be interested in three-parton correlations with the directions $v_1$, $v_2$ and $v_3$, which first appear at two loops~\cite{Ferroglia:2009ep,Ferroglia:2009ii}. We parametrize the cusp angles by $x_{ij}$, defined through $v_{ij} \equiv v_i \cdot v_j \equiv -(x_{ij} + x_{ij}^{-1})/2$.
Stripping the antisymmetric color structure, the two-loop tripole coefficient is the same for ordinary lines in QCD and SYM, as well as for supersymmetric lines in SYM with orthogonal scalar orientations:
\begin{equation}
 F_{1}^{(2)} = 8 \sum_{i,j,k} \varepsilon_{ijk} \, g_2(x_{ij}) \, r(x_{jk}) \ln(x_{jk}) \,,
\end{equation}
where the sum runs over permutations of $(1,2,3)$, and
\begin{align}
  g_2(x) &= \ln^2 x + \frac{\pi^2}{6} + r(x) \big[ \Li_2(1-x^2) + \ln^2 x \big] \,, \nonumber
  \\
  r(x) &= \frac{x^2+1}{x^2-1} \,.
\end{align}
Remarkably, the terms in the two-loop tripole coefficient factorize into products of single-angle functions. The symbol alphabet contains no letters involving more than one cusp angle.

From a different perspective, we note that the two-loop scattering amplitudes with massive partons can develop elliptic integrals and beyond~\cite{Buccioni:2026ttbar}, while the soft anomalous dimension only involves polylogarithms. If some of the lines become lightlike, the tripole coefficient simplifies further: with one lightlike line, the dependence on this lightlike direction only involves logarithms~\cite{Ferroglia:2009ii}; with two lightlike lines, the coefficient simply vanishes~\cite{Becher:2009kw}.

The beautiful structure of the two-loop result raises some natural questions about the soft anomalous dimension at higher orders: Does the simple relation among different theories and different Wilson lines survive? Does the factorization into single-angle functions persist? Do elliptic integrals appear in the anomalous dimension at higher loops, and how do the lightlike limits behave there? In this Letter, we address these questions by explicitly computing the three-loop tripole contributions to the soft anomalous dimension in QCD and SYM, using the regularization scheme of Ref.~\cite{Henn:2023pqn}. With the known single-parton and cusp anomalous dimensions, the tripole contributions determined in this Letter complete the three-loop soft anomalous dimension for amplitudes with three colored external partons of arbitrary masses.

\section{Summary of main results}
\label{sec:summary}

We consider the correlator of three Wilson lines introduced in Eq.~\eqref{eq:WilsonLine}. We do not impose color conservation, so that the result can be applied to amplitudes with an arbitrary number of external legs. At two loops there is only one tripole color structure, while at three loops a second tripole structure appears. The triple contribution to the soft anomalous dimension can be decomposed as
\begin{equation*}
\Gamma_{123} = \T_{123} F_1(x_{12},x_{23},x_{13}) + \sum_{i,j,k} \T_{iijk} F_{2,i}(x_{ij},x_{ik},x_{jk}) \,,
\end{equation*}
where the sum runs over cyclic permutations of $(1,2,3)$, and the color tensors are $\T_{ijk} = i f^{abc} T_i^a T_j^b T_k^c$ and $\T_{iijk} = f^{ade} f^{bce} \{T_i^a,T_i^b\} T_j^cT_k^d$.
The coefficient $F_1$ is totally antisymmetric, whereas $F_{2,i}$ is symmetric under $j\leftrightarrow k$.

For the gauge group $\mathrm{SU}(N_c)$ with coupling $g$, we set $a_s=g^2/(16\pi^2)$ and expand the tripole coefficients as
\begin{equation}
\begin{aligned}
 F_1&=a_s^2F_1^{(2)}+a_s^3N_c F_1^{(3)}+\ord(a_s^4),\\
 F_{2,i}&=a_s^3F_{2,i}^{(3)}+\ord(a_s^4).
\end{aligned}\label{eq:expansion}
\end{equation}

A central result of our calculation is a simple relation to the locally supersymmetric Wilson lines. Denote the three-loop coefficients at orthogonal scalar orientations ($s_i\cdot s_j=0$ for $i\ne j$) by $F_{1,\perp}^{(3)}$ and $F_{2,i,\perp}^{(3)}$, obtained in the companion \emph{Letter}~\cite{partI}. For ordinary Wilson lines in QCD and SYM, we find
\begin{align}
 F_1^{(3)}&=F_{1,\perp}^{(3)}+96[g_{3,1},g_1]+\lambda F_1^{(2)},\label{main}\\
 F_{2,2}^{(3)}&=F_{2,2,\perp}^{(3)}-6\sum_{w=2}^{4}\Delta_w(x_{12},x_{23})
 \nonumber\\
 &\quad-J_0(x_{12},x_{23},x_{13}).\label{symmetric}
\end{align}

The other $F_{2,i}^{(3)}$ follow by cyclic permutations. Remarkably, for ordinary Wilson lines, $F_{2,i}^{(3)}$ is identical in QCD and SYM, and the entire difference between the two theories is encoded in a single constant $\lambda$ multiplying the two-loop result $F_1^{(2)}$:
\begin{equation}
 \lambda=\begin{cases}
 \displaystyle\frac{116}{9}-\frac{40 T_F n_f}{9N_c},&\text{QCD},\\[4pt]
 \displaystyle\frac{110}{9}-\frac{20}{9}N_f-\frac{8}{9}N_s=-2,&\mathrm{SYM}.
 \end{cases}\label{lambda}
\end{equation}
Here $n_f$ counts Dirac fermions in the fundamental representation, while $N_f=4$ and $N_s=6$ count adjoint Weyl fermions and real scalars in $\mathcal{N}=4$ SYM, respectively. The coefficients refer to the $\MS$ and $\overline{\mathrm{DR}}$ schemes, respectively~\cite{Bardeen:1978MSbar,Harlander:2006DRbar}. Thus, matter content introduces no new angular dependence.

This universality becomes manifest upon defining the coupling through the lightlike cusp anomalous dimension~\cite{Grozin:2015kna,DelDuca:2017nll},
\begin{equation*}
 a_\cusp\equiv\frac{\gamma_\cusp}{4}
 =a_s+a_s^2N_c\left(\frac{\lambda}{2}+1-\frac{\pi^2}{3}\right)
 +\ord(a_s^3).
\end{equation*}
Reexpanding in $a_\cusp$ amounts to replacing $\lambda$ by $2\pi^2/3-2$ in Eq.~\eqref{main}; the ordinary-line tripoles are then universal between the two theories (see also Ref.~\cite{Henn2026} for fermion loops).

The relations in Eqs.~\eqref{main} and \eqref{symmetric} also establish that all weight-five polylogarithmic contributions in the $a_s$ expansion are inherited from the supersymmetric result. The remaining terms consist of lower-weight polylogarithms and a single non-polylogarithmic function $J_0$. Here $[f,g]=\sum_{i,j,k}\varepsilon_{ijk}f(x_{ij})g(x_{jk})$ is the antisymmetric bracket of two single-angle functions. With $g_1(x)=r(x)\ln x$, the two-loop result is $F_1^{(2)}=8[g_2,g_1]$. The function $g_{3,1}$ is given in Sec.~\ref{sec:antisymmetric}, and the weight-$w$ polylogarithmic functions $\Delta_w$ in Sec.~\ref{sec:symmetric}.

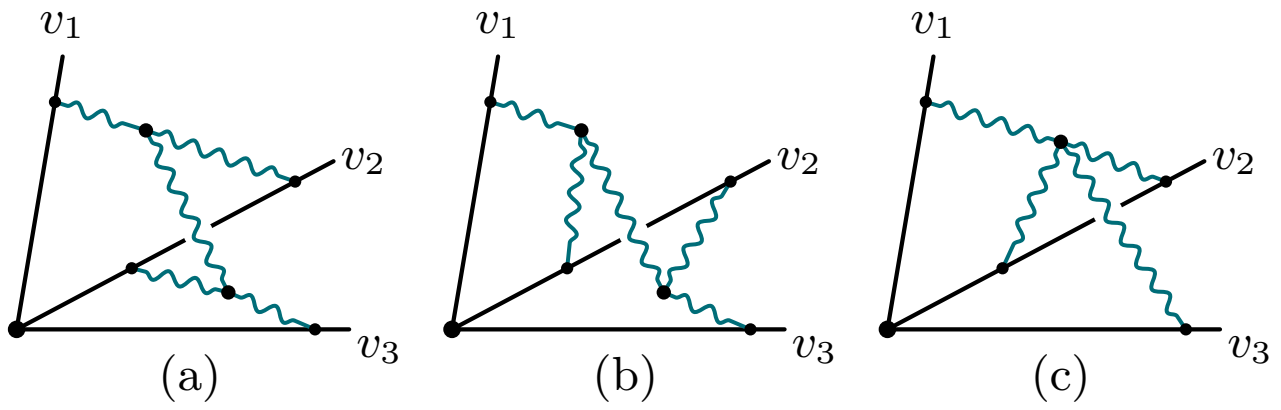
\begin{figure}[!t]
\makeatletter\def\@captype{figure}\makeatother
\centering
\begin{tikzpicture}[x=.94cm,y=.94cm,line cap=round,line join=round,
 ray/.style={black,line width=.8pt},
 gl/.style={sea,line width=.75pt,decorate,
   decoration={snake,amplitude=1.15pt,segment length=5.2pt,
     pre length=2.4pt,post length=2.4pt}}]
\foreach \i/\labeltext in {0/a,1/b,2/c}{
 \begin{scope}[xshift=\i*2.88cm]
 \coordinate(o)at(0,0);\coordinate(a)at(.27,1.60);
 \coordinate(b)at(.81,.43);\coordinate(c)at(1.96,1.04);
 \coordinate(d)at(2.10,0);
 \draw[ray](o)--(.324,1.92)node[above,font=\small]{$v_1$};
 \draw[ray](o)--(2.23,1.183)node[right,inner sep=1pt,font=\small]{$v_2$};
 \draw[ray](o)--(2.34,0)node[below right,inner sep=1pt,font=\small]{$v_3$};
 \ifnum\i=2
  \coordinate(q)at(1.22,1.32);
  \foreach \n in {a,b,c}{\draw[gl](q)--(\n);}
  \fill[white](intersection of q--d and o--c)circle(2.8pt);
  \draw[gl](q)--(d);
  \fill(q)circle(1.35pt);
 \else
  \coordinate(p)at(.91,1.40);\coordinate(q)at(1.49,.26);
  \draw[gl](a)--(p);
  \draw[gl](q)--(d);
  \ifnum\i=0
   \draw[gl](p)--(c);
   \draw[gl](q)--(b);
  \else
   \draw[gl](p)--(b);
   \draw[gl](q)--(c);
  \fi
  \fill[white](intersection of p--q and o--c)circle(2.8pt);
  \draw[gl](p)--(q);
  \foreach \n in {p,q}{\fill(\n)circle(1.35pt);}
 \fi
 \foreach \n in {a,b,c,d}{\fill(\n)circle(1.15pt);}
 \fill(o)circle(1.65pt);
 \node at (1.22,-.34) {(\labeltext)};
 \end{scope}}
\end{tikzpicture}
\caption{Topologies $I$, $H$ and $X$ involving a K3 geometry.}
\label{fig:H-diagrams}
\end{figure}

The difference in $F_{2,2}^{(3)}$ depends on the third angle $x_{13}$ only through $J_0$. Let $X_2$ denote the master integral of topology $X$ in Fig.~\ref{fig:H-diagrams}(c) with one squared eikonal denominator. Subtracting its endpoint contribution $X_2^{\rm sub}$, whose finite part is included in the functions $\Delta_w$ (see Eq.~\eqref{eq:X2finite}), we obtain the finite twofold integral representation
\begin{align}
 J_0&=\lim_{\eps\to0}(X_2-X_2^{\rm sub})\nonumber\\
 &=-8\int_{\substack{u,v>0\\u+v<1}}
 \frac{\dd u\,\dd v}{u(1-u)v(1-v)}\nonumber\\
 &\quad\times[\Phi(u,v)+\Phi(0,0)-\Phi(u,0)-\Phi(0,v)],
 \label{eq:J0twofold}
\end{align}
where
\begin{equation}
 \Phi(u,v)=
 \frac{[(1-u)(1-v)+uv]\,\mathcal W_3(y_1,y_2)}
 {4\sqrt{y_1^2-1}\sqrt{y_1^2+y_2-1}}.
 \label{eq:PhiJ0}
\end{equation}
Here the arguments $y_1,y_2$ and the explicit expression for the weight-three MPL function $\mathcal W_3$ are given in Eqs.~\eqref{supp:y12} and \eqref{supp:W3}, respectively, with $u=\beta_1$ and $v=\beta_5$ therein. The subtraction and derivation of this twofold integral with a K3 kernel are detailed in Sec.~\ref{supp:K3integral} of the Supplemental Material.

\section{Calculation}
\label{sec:calculation}

The diagrammatic origin of the corrections to the supersymmetric result can be understood by comparing the two Wilson-line operators in SYM. In the ten-dimensional notation $n_i=(v_i,-i\eta s_i)$, orthogonal scalar orientations give
\begin{equation*}
 n_i\cdot n_j=v_i\cdot v_j\quad(i\ne j),\qquad
 n_i^2=1-\eta^2.
\end{equation*}
Switching off the scalar coupling ($\eta=1\to0$) thus leaves contractions between different lines unchanged, but restores same-line contractions. These give rise to self-exchanges~\cite{Gardi:2021gzz} and additional numerator structures from metric contractions at the cubic and quartic vertices. Representative diagrams are shown in Fig.~\ref{fig:corrections} of the Supplemental Material. The corresponding radiative corrections and lower-order renormalization subtractions must also be evaluated with the appropriate Wilson-line couplings. The relations in Eqs.~\eqref{main} and \eqref{symmetric} result after combining these contributions.

To evaluate these diagrammatic corrections, we use dimensional regularization in QCD and dimensional reduction~\cite{Siegel:1979DRED} in $\mathcal{N}=4$ SYM, with $d=4-2\eps$ and UV renormalization performed in the $\MS$ and $\overline{\mathrm{DR}}$ schemes, respectively. The IR divergences are treated by introducing a residual energy $\delta$ for the last Wilson line~\cite{Henn:2023pqn}. After renormalizing the coupling and the gauge parameter~\cite{Grozin:2022umo}, the remaining divergences in the bare correlator can be subtracted by $Z_2^{-1} S_{0,0,\delta} Z_3$, where the factor $Z_2$ is recursively obtained from the two-line correlator. The soft anomalous dimension is then extracted from the simple pole of $Z_3$.

We generate the Feynman diagrams with \texttt{QGRAF}~\cite{Nogueira:1991ex}, perform the algebraic manipulations with \texttt{FORM}~\cite{Vermaseren:2000nd,Kuipers:2012rf}, and perform integration-by-parts (IBP) reduction to master integrals using \texttt{Kira}~\cite{Maierhofer:2017gsa,Lange:2025fba}. For the polylogarithmic contribution, we employ the method of canonical differential equations (DEs)~\cite{Henn:2013pwa}, constructing canonical bases with \texttt{DlogBasis}~\cite{Henn:2020lye}, \texttt{Libra}~\cite{Lee:2020zfb} and \texttt{INITIAL}~\cite{Dlapa:2020cwj}. We integrate these DEs in terms of multiple polylogarithms (MPLs)~\cite{Goncharov:2001iea,Vollinga:2004sn}, starting from the boundary point $x_{12}=x_{23}=x_{13}=1$. We work in the region $0<x_{ij}<1$; results for other regions follow by analytic continuation.

Computing the corrections rather than the full QCD result reduces the number of scalar integral representatives from 337 to 203. Of the 269 master-integral representatives entering the corrections, 252 can be reused or reconstructed from the supersymmetric calculation, leaving only one additional non-polylogarithmic input after the color projection.

The origin of these corrections is particularly transparent in the K3 topologies $I$, $H$ and $X$ shown in Figs.~\ref{fig:H-diagrams}(a)--(c), respectively. They are proportional to $v_{22}v_{13}$ in $X$ and to $v_{22}=v_2^2$ in $H$ and $I$. They arise from restored same-line contractions and are absent for supersymmetric Wilson lines. Combining these corrections, IBP reduction expresses the result in terms of the polylogarithmic integrals entering the supersymmetric tripole functions evaluated in the companion \emph{Letter}~\cite{partI}, and the finite master coefficient $[X_2]_0$, whose endpoint-subtracted part is $J_0$ (see Sec.~\ref{supp:K3topologies} of the Supplemental Material).

The K3 geometry underlying $X$, which enters $I$ and $H$ through their DEs, can be identified on the maximal cut of the scalar integral with a quartic vertex in Fig.~\ref{fig:H-diagrams}(c). At $\eps=0$, its loop-by-loop Baikov representation~\cite{Frellesvig:2024ymq} takes the form
\begin{equation}
 \Omega_3\propto\frac{\dd z_1\wedge\dd z_2\wedge\dd z_3}
 {\sqrt{P_1}\sqrt{P_2}}\,.
\end{equation}
The two polynomials are
\begin{align}
  P_1 &= \frac{1}{4} (\xi^2 - 1) z_3^2 + (\xi z_1 + z_2) z_3 + 1+z_1^2 \,, \nonumber
  \\
  P_2 &= \Delta - a z_2^2 + 2 c z_1 z_2 - b z_1^2 \,,
  \label{eq:P2}
\end{align}
where $\xi=v_{13}+2z_1z_2$, $a=v_{12}^2-1$, $b=v_{23}^2-1$, $c=v_{12}v_{23}-v_{13}$ and $\Delta=\mathrm{Det}(v_i \cdot v_j)=ab-c^2$. We can further integrate over $z_3$ along a contour joining the two roots of $P_1$ in $z_3$. This leads to the two-form
\begin{equation}
 \Omega_2\propto\frac{\dd z_1\wedge\dd z_2}{\sqrt{\xi^2-1}\sqrt{P_2}}.
 \label{K3}
\end{equation}
For generic kinematics, the degree-six polynomial under the square root in Eq.~\eqref{K3} defines a K3 surface $w^2=(\xi^2-1)P_2$ upon resolution of singularities. Square roots of degree-six polynomials also arise in the two-loop mixed QCD--electroweak corrections to Drell--Yan production~\cite{Besier:2019hqd} and in three-loop banana integrals~\cite{Bloch:2014qca,Duhr:2025tdf,Pogel:2025bca}.

Alternatively, we observe that $J_0$ can be conveniently constructed from a four-point position-space correlator integrated along the Wilson lines. In Feynman-parameter space, this correlator maps onto a one-loop box integral whose kinematics are determined by the Wilson-line insertion points. Using a projective parametrization and integrating out four parameters after endpoint subtraction, we arrive at the twofold integral representation in Eqs.~\eqref{eq:J0twofold} and \eqref{eq:PhiJ0}.

In the two-massive limit, the K3 geometry degenerates to an elliptic curve, allowing us to obtain closed-form results in terms of MPLs and elliptic multiple polylogarithms (eMPLs)~\cite{BrownLevin2011,Broedel:2017kkb,BroedelEtAl2018Symbol,BroedelEtAl2019Pure,BroedelEtAl2019Feynman}. We next examine the analytic structures of the two independent tripole functions and their simplifications in successive lightlike limits.

\section{Antisymmetric tripole}
\label{sec:antisymmetric}

We first consider the coefficient $F_1^{(3)}$ of the antisymmetric color tensor $\mathcal{T}_{ijk}$.
It receives contributions from the difference of diagrams (a) and (b) in Fig.~\ref{fig:H-diagrams}, while diagram (c) does not contribute.
Although both diagrams involve K3 integrals, we find that the K3 contributions cancel in their difference, as can be demonstrated using integration-by-parts reduction and the DEs~\cite{SM}.
Consequently, $F_1^{(3)}$ can be expressed entirely in terms of MPLs.
Furthermore, individual master integrals contain mixed symbol letters such as $x_{13}+x_{12}x_{23}$ and $1+x_{12}x_{23}x_{13}$, all of which cancel in the antisymmetric combination.
Interestingly, these mixed letters are precisely the factors in the numerator of the Gram determinant $\Delta$ entering the K3 geometry in Eq.~\eqref{K3}, suggesting a possible connection between the two cancellations.

The symbol alphabet of $F_1^{(3)}$ thus reduces to the same six letters as at two loops, $\{x_{ij},\,1-x_{ij}^2\}$ with $i<j$, each depending on a single cusp angle.
Remarkably, the full result also retains the factorized structure observed at two loops.
It can be expressed as a sum of products of two single-angle functions, each of which can be written in terms of harmonic polylogarithms (HPLs)~\cite{Remiddi:1999ew}.
Let $H_{a_1,\ldots,a_n}$ denote HPLs evaluated at $1-x^2$ for $x\in\{x_{12},x_{13},x_{23}\}$.
We define the following helper functions of uniform transcendentality (UT): $\ell=\ln x=-H_1/2$, $h_2=H_{0,1}+\ell^2$, and
\begin{align*}
 h_{3,1}&=\tfrac14 H_{1,0,1}-\tfrac16\ell^3,\enspace h_{3,2}=-\tfrac12 H_{0,0,1}-\tfrac14 H_{0,1,1}-h_{3,1},\\
 h_{4,1}&=-\tfrac18 H_{1,1,0,1}-\tfrac1{24}\ell^4,\\
 h_{4,2}&=\tfrac14 H_{0,1,0,1}+\tfrac18 H_{0,1,1,1}-h_{4,1},\\
 h_{4,3}&=64h_{4,1}-(\ell^2+2\pi^2)h_2-4\ell h_{3,1}+27\zeta_3\ell,\\
 h_{4,4}&=-64h_{4,2}-96\ell h_{3,2}+12h_2^2+\tfrac43\ell^4+\tfrac83\pi^2\ell^2.
\end{align*}
The single-angle functions entering $F_1^{(3)}$ are composed of these UT ingredients and $r=r(x)$:
\begin{align*}
 g_1&=r\ell,\qquad g_2=\ell^2+\zeta_2+r h_2,\\
 g_{3,1}&=r h_{3,2}-h_{3,1}-\tfrac34\zeta_3,\\
 g_{3,2}&=32r^2h_{3,1}-\tfrac83(2\ell^2+\pi^2)g_1+16\zeta_3,\\
 g_4&=r^2h_{4,4}+\tfrac83r h_{4,3}-8\pi^2\ell^2-\tfrac83\ell^4-\tfrac{13}9\pi^4.
\end{align*}

In this notation, the orthogonal supersymmetric contribution to Eq.~\eqref{main} takes the form
\begin{equation}
 F_{1,\perp}^{(3)}=[g_4,g_1]+[g_2,g_{3,2}]\,.
 \label{eq:F1perp}
\end{equation}
Together with Eq.~\eqref{main}, this gives the full three-loop coefficient for ordinary Wilson lines. The maximal weight of the result is five, while only HPLs up to weight four are involved. Interestingly, every term retains at least one of the two single-angle functions $g_1$ and $g_2$ already present in the two-loop result.

Finally, we show that $F_1$ obeys the same single-cusp factorization formula as its supersymmetric counterpart in the companion \emph{Letter}~\cite{partI}: the full result through three loops follows from its single-lightlike limit and the normalized cusp anomalous dimension.
We take line~3 lightlike by sending $x_{13},x_{23}\to0$ at fixed $x_{12}$ and $x_{13}/x_{23}$.
As $x\to0$, $g_1(x)\sim-\ln x$, while all other $g$ functions vanish.
Consequently, the term $[g_2,g_{3,2}]$ in Eq.~\eqref{eq:F1perp} drops out entirely.
As at two loops, the dependence on the lightlike direction becomes purely logarithmic. At leading power we find $F_1 = \mathcal{G}(x_{12})\ln(x_{13}/x_{23})$, where for ordinary Wilson lines
\begin{equation}
  \mathcal{G} = 8a_s^2g_2 + a_s^3N_c ( g_4 + 96g_{3,1} + 8\lambda g_2 ) + \ord(a_s^4) \,.
\end{equation}
Compared with Eqs.~\eqref{main} and \eqref{eq:F1perp}, $[\mathcal G,g_1]$ lacks $a_s^3N_c[g_2,g_{3,2}]$, which we recover from the angle-dependent cusp anomalous dimension $\Gamma_2$ through two loops~\cite{Korchemsky:1987wg,Kidonakis:2009ev,Grozin:2015kna}.
Dividing $\Gamma_2$ by its lightlike slope and omitting angle-independent constants yields
\begin{equation}
  \mathcal{C} = g_1 + a_sN_c ( 2g_2 + \tfrac18 g_{3,2} )+ \ord(a_s^2)\,.
\end{equation}
Since $[g_2,g_2]=0$, only the $g_{3,2}/8$ term in the correction to $\mathcal C$ contributes when paired with the leading $8g_2$ in $\mathcal G$. This gives precisely the missing term $[g_2,g_{3,2}]$. Comparing with Eqs.~\eqref{main} and \eqref{eq:F1perp}, we find
\begin{equation}
  F_1=[\mathcal{G},\mathcal{C}]+\ord(a_s^4)\,.
 \label{recon}
\end{equation}

\section{Symmetric tripole}
\label{sec:symmetric}

We now turn to the symmetric color structures $\T_{iijk}$. Due to the symmetry, we consider $\T_{2231}$ only, and the other ones can be obtained by exchanging the variables.
The corresponding coefficient $F_{2,2}^{(3)}$ receives a contribution from the sum of the three diagrams in Fig.~\ref{fig:H-diagrams}.
In contrast to the antisymmetric channel, the symmetric channel retains the K3 contribution~\cite{SM}, captured by the endpoint-subtracted master integral $J_0$ in Eq.~\eqref{symmetric}.

The supersymmetric term $F_{2,2,\perp}^{(3)}$ has weight five, which involves four symbol letters beyond those in $F_1^{(3)}$.
These additional letters are exactly the factors in the numerator of $\Delta$ in Eq.~\eqref{eq:P2}, which were cancelled in the antisymmetric tripole.
Therefore, the symmetric tripole indeed involves kinematic correlations among the three directions.

The lower-weight corrections $\Delta_w$ in Eq.~\eqref{symmetric} factorize into single-angle functions.
Using the HPL notation of Sec.~\ref{sec:antisymmetric}, we introduce two additional UT functions,
\begin{equation}
 h_{3,3}=\tfrac14 H_{0,1,1}-\tfrac16\ell^3,\quad
 h_{4,5}=\tfrac18 H_{1,0,1,1}+\tfrac1{24}\ell^4.
\end{equation}

We combine them into the single-angle functions
\begin{align}
 d_3&=\tfrac{32}{3}h_{3,3}-\tfrac{16}{9}g_1(\ell^2+2\pi^2)-8\zeta_3,\nonumber\\
 d_4&=\tfrac{32}{3}r h_{4,5}+\tfrac49\ell^2(\ell^2+2\pi^2)
 +8\zeta_3g_1+\tfrac{28}{135}\pi^4.
\end{align}
The result then takes the form
\begin{align}
  \Delta_2&=\tfrac{32}{9}\pi^2, \nonumber\\
  \Delta_3&=d_3(x_{12})+d_3(x_{23}), \nonumber\\
  \Delta_4&=d_4(x_{12})+d_4(x_{23}) \nonumber\\
  &-g_1(x_{12})d_3(x_{23})-g_1(x_{23})d_3(x_{12}) \nonumber \\
  &-\tfrac32\Delta_2\,g_1(x_{12})g_1(x_{23}).
\end{align}

With the result for $F_{2,2}^{(3)}$, the expressions for $F_{2,1}^{(3)}$ and $F_{2,3}^{(3)}$ can be obtained by permutations. It is evident that the three-loop soft anomalous dimension for amplitudes with three or more massive partons must involve K3 geometry. This is the first appearance of functions beyond MPLs in the universal infrared structure of gauge-theory scattering amplitudes.

As in the antisymmetric channel, the function space simplifies as we take successive lightlike limits. In the symmetric channel we must also track the logarithmic divergences of the individual coefficients.

\emph{Single lightlike limit.} We take line 3 lightlike at fixed $x_{12}$ and $R=x_{13}/x_{23}$. In each $F_{2,i}^{(3)}$, the divergent logarithms from $\Delta_3$ and $\Delta_4$ cancel against those from $J_0$. All remaining divergences come from the weight-five term $F_{2,i,\perp}^{(3)}$. We first examine the finite contribution from the K3 integral.
The degeneration of the K3 surface can be easily seen from Eq.~\eqref{K3}. As $v_{23}\to-\infty$, $v_{13}/v_{23}\to x_{23}/x_{13}$. Writing $z_2=-v_{23}\eta$, we find
\begin{equation}
 \frac{\xi^2-1}{v_{23}^2}\longrightarrow
 \left(2z_1\eta-\frac{x_{23}}{x_{13}}\right)^2.
 \label{eq:lightlikeXi}
\end{equation}
As a result, the two branch points of $\sqrt{\xi^2-1}$ coalesce. Localizing $\eta$ at the corresponding pole, we can see that the geometry in the single lightlike limit is controlled by
\begin{equation}
 -\frac{z_1^2 P_2}{v_{23}^2}\longrightarrow
 z_1^4+\left(1-\frac{x_{23}}{x_{13}}v_{12}\right)z_1^2
 +\frac{x_{23}^2}{4x_{13}^2}\left(v_{12}^2-1\right),
 \label{eq:lightlikeP2}
\end{equation}
which corresponds to an elliptic curve.

In this limit, $J_0(x_{12},x_{23},x_{13})$ in $F_{2,2}^{(3)}$ degenerates to an elliptic iterated integral $E_0(x_{12},R)$ plus MPLs. The function $E_0$ can be expressed in terms of elliptic multiple polylogarithms (eMPLs) of total weight four. The elliptic part of $J_0$ in $F_{2,1}^{(3)}$ is $E_0(x_{12},1/R)$, while no elliptic contribution survives in $F_{2,3}^{(3)}$. The explicit \mbox{eMPL} representation of $E_0$ is provided in the ancillary file \texttt{TwoMassive.wl} (see Sec.~\ref{supp:elliptic} of the Supplemental Material).

To isolate a finite coefficient, we now use color conservation. We express the two-parton structure $f^{ade}f^{bce}\{T_i^a,T_i^b\}\{T_j^c,T_j^d\}$ in terms of the dipole $T_i\cdot T_j$ and the symmetric tripoles $\T_{iijk}+\T_{jjik}$ summed over $k\neq i,j$. We can then express any two of the three symmetric tripole structures in terms of the remaining one and quadrupole structures. Taking two Wilson lines to coincide fixes the coefficient of the two-parton tensor to $F_\parallel(x_{ij})/4$, where $F_\parallel(x)=F_{2,2}^{(3)}(x,x,-1)$. The resulting combination
\begin{equation}
 F_{2,\mathrm{comb}}^{(3)}=\sum_{i=1}^3 F_{2,i}^{(3)}-\tfrac12\sum_{1\le i<j\le 3}F_\parallel(x_{ij})
 \label{eq:Fcomb}
\end{equation}
is finite in the single lightlike limit. The two-parton terms cancel all weight-five divergences in the sum over $i$.

For a three-parton amplitude such as $e^+e^-\to Q\bar Qg$, color conservation gives $\T_{123}=0$ and $\T_{1123}=\T_{2231}=\T_{3312}$. Since $F_\parallel$ contains only MPLs, the elliptic part of $F_{2,\mathrm{comb}}^{(3)}$ is $-E_0(x_{12},R)-E_0(x_{12},1/R)$. From the integral representation of $E_0$, we find that the two terms have the same sign for $0<x_{12}<1$ and $R>0$. Thus the elliptic contribution survives the color projection onto the $Q\bar Qg$ amplitude.

\emph{Double lightlike limit.} We now take line 1 lightlike as well, keeping $\rho=x_{12}x_{23}/x_{13}>0$ fixed. The elliptic curve degenerates to a rational curve. The two elliptic contributions have different limits,
\begin{equation}
 \lim_{x_{12}\to0} E_0(x_{12},x_{12}/\rho)=F_0(\rho),\enspace
 \lim_{x_{12}\to0} E_0(x_{12},\rho/x_{12})=0,
 \label{eq:E0double}
\end{equation}
where $F_0(\rho)$ consists of weight-four MPLs with indices $0,\pm i$ and argument $\sqrt{\rho}$. Hence, all three coefficients become polylogarithmic in the double lightlike limit. For each repeated line, the divergent logarithms from $\Delta_3$ and $\Delta_4$ again cancel against those from $J_0$. We therefore find
\begin{equation}
 F_{2,i}^{(3)}=F_{2,i,\perp}^{(3)}+\tfrac{64}{3}\pi^2-64\zeta_3-\tfrac{8}{15}\pi^4-\delta_{i2}F_0(\rho).
 \label{eq:F2double}
\end{equation}
As in the single lightlike limit, the weight-five divergences cancel in $F_{2,\mathrm{comb}}^{(3)}$. The resulting finite function depends only on $\rho$ and is denoted by $F_{h2}^{(3)}(\rho)$, following Ref.~\cite{Liu:2022elt}. To compare with their result, we analytically continue to $\rho=-r_h+i0$, where the sign of the imaginary part follows from our convention of outgoing Wilson lines. The real part of our result agrees with~\cite{Liu:2022elt}, while our amplitude-level calculation also determines the imaginary part.

\emph{Triple lightlike limit.} Finally, taking all three lines lightlike, we recover the known massless tripole constant~\cite{Almelid:2015jia}, which reads
\begin{equation}
 F_{h2}^{(3)}(0)=48(\zeta_5+2\zeta_2\zeta_3).
 \label{eq:Fh2massless}
\end{equation}

The following figure shows how the symmetric tripole simplifies from K3 integrals to constants as the external partons become massless one by one.
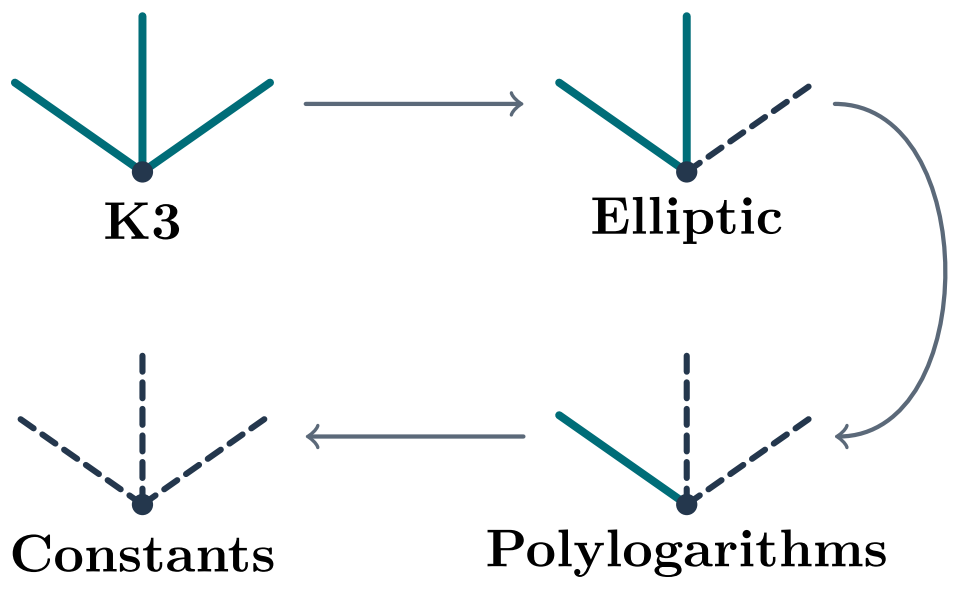
\begin{figure}[h!]
\centering
\begin{tikzpicture}[x=1cm,y=1cm,font=\small,line cap=round,line join=round]
\foreach \i/\xx/\yy/\lab in {0/0/0/{K3},1/3.6/0/{Elliptic},2/3.6/-2.20/{Polylogarithms},3/0/-2.20/{Constants}}{
 \begin{scope}[shift={(\xx,\yy)}]
 \coordinate (o) at (0,0);
 \foreach \j/\angle in {0/145,1/90,2/35}{
  \ifnum\j<\numexpr3-\i\relax
   \draw[sea,line width=1.5pt] (o)--++(\angle:1.03);
  \else
   \draw[ink,densely dashed,line width=1.15pt] (o)--++(\angle:1.03);
  \fi
 }
 \fill[ink] (o) circle(2pt);
 \node[font=\normalsize\bfseries] at (0,-.32) {\lab};
 \end{scope}}
\draw[->,ink!75,line width=.8pt] (1.08,.45)--(2.52,.45);
\draw[->,ink!75,line width=.8pt] (4.58,.45) .. controls (5.55,.45) and (5.55,-1.75) .. (4.58,-1.75);
\draw[->,ink!75,line width=.8pt] (2.52,-1.75)--(1.08,-1.75);
\end{tikzpicture}
\caption{Successive lightlike limits of the symmetric tripole coefficients.}
\label{fig:hierarchy}
\end{figure}

\section{Conclusions}
In this work we determined the three-loop soft anomalous dimension for scattering amplitudes with three massive colored partons. Our results reveal a remarkable universality of three-loop tripole correlations for ordinary Wilson lines across gauge theories when expressed in terms of the coupling defined by the lightlike cusp anomalous dimension. While the factorization into single-angle functions persists in the antisymmetric tripole, it breaks down in the symmetric channel, where genuinely three-angle functions emerge. We obtain a closed-form expression for the two-mass tripole in terms of MPLs and eMPLs, recover the known real part of the one-mass tripole and determine its imaginary part, and reproduce the massless result.

Perhaps the most striking implication of our results is that functions beyond multiple polylogarithms are no longer confined to the finite parts of scattering amplitudes but also enter their universal infrared poles. In particular, the elliptic contribution survives color conservation in $Q\bar Qg$ amplitudes. Our results provide an essential ingredient for the infrared subtraction of three-loop QCD amplitudes involving massive partons and shed light on the analytic structures required for precision predictions of heavy-quark production at colliders.

\section*{Acknowledgments}
We thank Simon Metayer, Calum Milloy and Zhiming Sun for their collaboration in the early stages of this work. We also thank Ilya Feige and \mbox{Zelong Liu} for useful discussions. This work was supported by the National Natural Science Foundation of China under Grant Nos.~12357077, 12535003, 12375097 and 12547104. GPT Astra~6.2 and 6.3 and Codex (OpenAI) were used to assist with symbolic computations, numerical checks and manuscript preparation. The authors directed and verified these calculations and take full responsibility for all results.

\vspace{-6pt}
\section*{Data availability}
\vspace{-5pt}
The analytic expressions and numerical benchmarks are provided in the Supplemental Material and the accompanying ancillary files.

\vspace{-12pt}
\let\originalbibfont\bibfont
\renewcommand{\bibfont}{\originalbibfont\setlength{\baselineskip}{0.968\baselineskip}}
\makeatletter
\let\originalFMNlist\@FMN@list
\def\@FMN@list{\originalFMNlist\par\addvspace{5pt}}
\makeatother
\bibliography{QCD_Tripoles_LLY}
\makeatletter
\let\@FMN@list\originalFMNlist
\makeatother
\let\bibfont\originalbibfont
\ifdefined\MainOnly
\else
\clearpage
\onecolumngrid
\begin{center}
{\Large\bfseries Supplemental Material\par}
{\normalsize Three-Loop Tripole Correlations in the Soft Anomalous Dimension of Massive Partons\par}
\end{center}
\vspace{6pt}
\twocolumngrid
\setcounter{section}{0}
\renewcommand{\thesection}{S\arabic{section}}
\renewcommand{\theHsection}{supp.\arabic{section}}
\setcounter{equation}{0}
\renewcommand{\theequation}{S\arabic{equation}}
\renewcommand{\theHequation}{supp.\arabic{equation}}
\setcounter{figure}{0}
\renewcommand{\thefigure}{S\arabic{figure}}
\renewcommand{\theHfigure}{supp.\arabic{figure}}
\raggedbottom

\section{Cancellation and noncancellation of K3 contributions}
\label{supp:K3topologies}

\begin{figure}[t]
 \centering
 \includegraphics[width=.72\columnwidth]{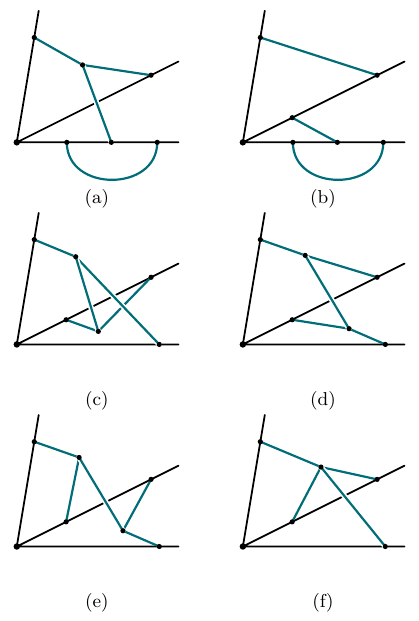}
 \caption{Representative three-loop topologies contributing to the difference upon switching off the scalar couplings. (a,b) Same-line self-exchanges dressing a three-gluon web and a multiple-exchange web; (c) two attachments on the middle line meeting at a cubic vertex; (d,e) the two H orderings; (f) the quartic-vertex topology. For (c)--(f), only the restored same-line metric contractions contribute to the difference, not the full diagrams. Permutations, other orderings, radiative corrections and renormalization subtractions are implicit.}
 \label{fig:corrections}
\end{figure}

We set $\delta=1$ and write $k_{ij}=k_i+k_j$, $k_{123}=k_1+k_2+k_3$.
The eight propagators of $X$ are common to all three diagrams in Fig.~\ref{fig:H-diagrams}:
\begin{align*}
 D_1&=k_1^2,&D_2&=k_2^2,\\
 D_3&=k_3^2,&D_4&=k_{123}^2,\\
 D_5&=v_1\cdot k_1,&D_6&=-v_2\cdot k_{13},\\
 D_7&=-v_2\cdot k_{123},&D_8&=v_3\cdot k_3-1.
\end{align*}
Topologies $I$ and $H$ have one additional propagator each:
\begin{equation*}
 I:\; D_9=k_{23}^2,\qquad H:\; D_{10}=k_{12}^2.
\end{equation*}
For the numerators we introduce the following auxiliary scalar products:
\begin{align*}
 D_{11}&=v_1\cdot k_{12},&D_{12}&=v_1\cdot k_{123},\\
 D_{13}&=v_2\cdot k_1,&D_{14}&=v_3\cdot k_2,\\
 D_{15}&=v_3\cdot k_{12}.
\end{align*}
We work on the $X$ cut in this section, and ignore other polylogarithmic subsectors of $I$ and $H$. Therefore, we do not explicitly write $D_1$--$D_8$ in the integrands unless necessary.

We first consider the contribution from these topologies to the color-antisymmetric coefficient $F_1^{(3)}$.
It involves the difference between the $I$ and $H$ diagrams, while the $X$ diagram does not contribute.
For our purpose, we only need the $1/\epsilon$ term in this difference, which we denote as $\mathcal{A}$.
It can be decomposed according to the kinematic prefactors as
\begin{equation}
  \mathcal{A} = \mathcal{A}_0 + v_{12}v_{23} \mathcal{A}_1 + v_{12} \mathcal{A}_{12} + v_{23} \mathcal{A}_{23} + v_{13} \mathcal{A}_{13} \,.
  \label{supp:Adecomp}
\end{equation}
The corresponding integrands on the $X$ cut are
\begin{equation}
\begin{aligned}
 \mathcal{A}_0 &\longleftrightarrow
 \frac{D_{11}(D_{15}+\frac12)}{D_{10}}
 -\frac{D_{12}(D_{14}+\frac12)}{D_9},
 \\
 \mathcal{A}_1 &\longleftrightarrow
 \frac12\left(\frac{D_9}{D_{10}}-\frac{D_{10}}{D_9}\right),\\
 \mathcal{A}_{12} &\longleftrightarrow
 D_{13} \left(D_{15}-D_{14}+\frac14\right)
 \left(\frac1{D_9}-\frac1{D_{10}}\right),\\
 \mathcal{A}_{23} &\longleftrightarrow
 D_{13}(D_{11}-D_{12})
 \left(\frac1{D_9}-\frac1{D_{10}}\right),\\
 \mathcal{A}_{13} &\longleftrightarrow
 D_{13}^2\left(\frac1{D_{10}}-\frac1{D_9}\right).
\end{aligned}
\label{supp:Hpair}
\end{equation}
The two terms in each line involve the propagators $D_9$ and $D_{10}$ of $I$ and $H$. It is clear that the integrals in topology $X$ do not directly contribute to $\mathcal{A}$.

We reduce the integrals for each $\mathcal{A}_\alpha$ to a common set of master integrals. We choose master integrals without numerators, and therefore we only list the indices corresponding to $D_1$--$D_{10}$ in the following.
The six masters of topology $X$ are
\begin{align*}
 X_1&=\epsilon \, F[1,1,1,1,1,1,1,1,0,0],\\
 X_2&=F[1,1,1,1,2,1,1,1,0,0],\\
 X_3&=F[1,1,1,1,1,2,1,1,0,0],\\
 X_4&=F[1,1,2,1,1,1,1,1,0,0],\\
 X_5&=F[1,1,2,1,2,1,1,1,0,0],\\
 X_6&=F[2,1,1,1,1,1,1,1,0,0],
\end{align*}
For topology $I$ we take
\begin{align*}
 I_1&=F[1,1,1,1,1,1,1,1,1,0],\\
 I_2&=F[1,1,1,1,2,1,1,1,1,0],\\
 I_3&=F[1,1,1,1,1,2,1,1,1,0],\\
 I_4&=F[1,1,2,1,1,1,1,1,1,0],\\
 I_5&=F[1,1,2,1,2,1,1,1,1,0],\\
 I_6&=F[2,1,2,1,1,1,1,1,1,0],\\
 I_7&=F[2,1,1,1,1,1,1,1,1,0],\\
 I_8&=F[2,1,1,1,2,1,1,1,1,0].
\end{align*}
For topology $H$ we take
\begin{align*}
 H_1&=F[1,1,1,1,1,1,1,1,0,1],\\
 H_2&=F[1,1,1,1,1,2,1,1,0,1],\\
 H_3&=F[1,1,1,1,2,1,1,1,0,1],\\
 H_4&=F[2,1,1,1,1,1,1,1,0,1],\\
 H_5&=F[2,1,1,1,1,2,1,1,0,1],\\
 H_6&=F[2,1,1,2,1,1,1,1,0,1],\\
 H_7&=F[1,1,1,1,1,1,1,1,0,2],\\
 H_8&=F[1,1,1,2,1,2,1,1,0,1].
\end{align*}
It is important to note that the K3 integrals enter $X_i$ at order $\epsilon^0$, and enter $I_i$ and $H_i$ at order $\epsilon^1$. After reduction, we find that the $\mathcal{A}_\alpha$ functions receive contributions up to these orders. Therefore, we need to figure out whether the K3 components cancel in the end.

Let $X=(X_1,\ldots,X_6)^{\mathrm{T}}$, $I=(I_1,\ldots,I_8)^{\mathrm{T}}$ and $H=(H_1,\ldots,H_8)^{\mathrm{T}}$. Their differential equations with respect to $x_{ij}$ take the form
\begin{equation}
\begin{aligned}
\dd X &= B_X \, X + \text{sub-sectors} \,,
\\
\dd I &= B_I \, I + \epsilon \, C_I \, X + \text{sub-sectors} \,,
\\
\dd H &= B_H \, H + \epsilon \, C_H \, X + \text{sub-sectors} \,,
\end{aligned}
\end{equation}
where the matrices $B_X$, $B_I$, $C_I$, $B_H$ and $C_H$ are regular at $\eps=0$. The explicit $\eps$ in front of $C_I$ and $C_H$ explains why the K3 components appear in $I_i$ and $H_i$ at one order higher than in $X_i$. The sub-sector dependence only leads to MPLs, and we omit these terms here.

Using the above information, we can perform the reduction and derive the differential equations for $\mathcal{A}_\alpha$. We then need to check whether they involve the following K3 components:
\begin{equation}
 [X_{1,\ldots,6}]_0,\quad
 [I_{1,\ldots,8}]_1,\quad [H_{1,\ldots,8}]_1 ,
 \label{supp:Horders}
\end{equation}
where the subscript $n$ denotes the coefficient of $\epsilon^n$ in the Laurent expansion.
For convenience, we define $\Pi$ to be the operator projecting a reduction result into the space spanned by the K3 components listed in Eq.~\eqref{supp:Horders}.
Already at the level of reduction, we find that $\mathcal{A}_0$, $\mathcal{A}_{13}$ and $\mathcal{A}_{23}$ do not involve any K3 components, i.e.,
\begin{equation}
\Pi \mathcal{A}_0 = \Pi \mathcal{A}_{13} = \Pi \mathcal{A}_{23} = 0 \,.
\end{equation}
For the remaining two functions, we can introduce the following rescaling:
\begin{equation}
\frac{x_{12}^2-1}{x_{12}} \, \mathcal{A}_{12} \,, \quad \frac{x_{12}^2-1}{x_{12}} \, \frac{x_{23}^2-1}{x_{23}} \, \mathcal{A}_{1} \,.
\end{equation}
The total derivatives of both rescaled functions are free of the K3 components in Eq.~\eqref{supp:Horders}. Therefore, we conclude that the K3 components cancel in the color-antisymmetric coefficient $F_1^{(3)}$.

We now turn to consider the contribution from the K3 topologies to the color-symmetric coefficient $F_{2,2}^{(3)}$ in the $\T_{2231}$ projection. The anticommutator selects the sum of the $I$ and $H$ diagrams, and diagram $X$ also contributes. We again take the $1/\epsilon$ term in this sum, denoted as $\mathcal{S}$. Its kinematic decomposition is
\begin{equation}
\mathcal{S}=\mathcal{S}_0+v_{12}v_{23}\mathcal{S}_1
+v_{12}\mathcal{S}_{12}+v_{23}\mathcal{S}_{23}+v_{13}\mathcal{S}_{13}\,.
\end{equation}
The corresponding integrands on the $X$ cut are
\begin{equation}
\begin{aligned}
 \mathcal{S}_0 &\longleftrightarrow
 \frac{2D_{11}(D_{15}+\frac12)}{D_{10}}
 +\frac{2D_{12}(D_{14}+\frac12)}{D_9},\\
 \mathcal{S}_1 &\longleftrightarrow
 \frac{D_9}{D_{10}}+\frac{D_{10}}{D_9}+2,\\
 \mathcal{S}_{12} &\longleftrightarrow
 -2D_{13}\left(D_{15}-D_{14}+\frac14\right)
 \left(\frac1{D_9}+\frac1{D_{10}}\right),\\
 \mathcal{S}_{23} &\longleftrightarrow
 -2D_{13}(D_{11}-D_{12})
 \left(\frac1{D_9}+\frac1{D_{10}}\right),\\
 \mathcal{S}_{13} &\longleftrightarrow
 2D_{13}^2\left(\frac1{D_{10}}+\frac1{D_9}\right)-1.
\end{aligned}
\end{equation}

We now perform the reduction of the integrals and project the $\mathcal{S}_\alpha$ functions into the K3 components. The situation turns out to be different from the antisymmetric term, since $\mathcal{S}_0$ and $\mathcal{S}_{13}$ evidently receive K3 contributions:
\begin{equation}
\begin{aligned}
 \Pi\mathcal{S}_0 &= v_{13}[X_1]_0+\frac16[X_2]_0,\\
 \Pi\mathcal{S}_{13} &= -[X_1]_0,\\
 \Pi\mathcal{S}_{23} &= 0.
\end{aligned}
\end{equation}
For $\mathcal{S}_{12}$ and $\mathcal{S}_1$ we use the same rescalings as in the antisymmetric channel. The total derivatives of
\begin{equation}
 \frac{x_{12}^2-1}{x_{12}}\,\mathcal{S}_{12}\,,\quad
 \frac{x_{12}^2-1}{x_{12}}\,\frac{x_{23}^2-1}{x_{23}}\,\mathcal{S}_1
\end{equation}
are free of the K3 components in Eq.~\eqref{supp:Horders}. Using $v_2^2 = 1$, it is clear that the combined K3 contribution does not vanish:
\begin{equation}
  \Pi \mathcal{S} = \frac{1}{6} [X_2]_0 \,.
\end{equation}

\section{Evaluation of the master integral \texorpdfstring{$X_2$}{X2}}
\label{supp:K3integral}

We now evaluate the finite part of $X_2$ that survives in the symmetric color channel. The integral contains the eight propagators of topology $X$ defined in Sec.~\ref{supp:K3topologies}, with $D_5$ squared. We assign the Feynman parameters $\alpha_1,\ldots,\alpha_4$ to $D_1,\ldots,D_4$ and $\lambda\alpha_5,\lambda\alpha_6,\lambda\alpha_7,\lambda$ to $D_5,\ldots,D_8$, respectively. The Jacobian for the last four parameters is $\lambda^3$, and the squared propagator supplies a factor $\lambda\alpha_5$. Using the Cheng--Wu theorem~\cite{ChengWu1969,ChengWu1987} to fix the sum of the first four parameters, we obtain
\begin{align}
 X_2={}&-e^{3\gamma_E\eps}\Gamma(3+3\eps)\nonumber\\
 &\times\int_0^\infty\dd^7\bm{\alpha}\,\dd\lambda\,
 \delta\Big(1-\sum_{i=1}^4\alpha_i\Big)
 \frac{\lambda^4\alpha_5\mathcal U^{1+4\eps}}{\mathcal F^{3+3\eps}}\,.
 \label{supp:X2Symanzik}
\end{align}
The two Symanzik polynomials are
\begin{align}
 \mathcal U&=\sum_i\prod_{j\ne i}\alpha_j,\quad
 \mathcal F=\lambda\mathcal U+\lambda^2\mathcal W,\nonumber\\
 \mathcal W&=\frac14\sum_{i<j}(Z_i-Z_j)^2\prod_{k\ne i,j}\alpha_k,
 \label{supp:X2polynomials}
\end{align}
where the indices $i,j,k$ take values from $\{1,2,3,4\}$, and
\begin{align}
 Z_1&=\alpha_5 v_1, & Z_2&=\alpha_6 v_2,\nonumber\\
 Z_3&=v_3, & Z_4&=(\alpha_6+\alpha_7)v_2.
\end{align}
Integrating over $\lambda$, we arrive at
\begin{align}
 X_2={}&-e^{3\gamma_E\eps}\Gamma(2-3\eps)\Gamma(1+6\eps)\nonumber\\
 &\times\int_0^\infty\dd^7\bm{\alpha}\,
 \delta\Big(1-\sum_{i=1}^4\alpha_i\Big)
 \frac{\alpha_5}{\mathcal U^{2\eps}\mathcal W^{2-3\eps}}\,.
 \label{supp:X2scale}
\end{align}
To extract the finite part of $X_2$, we first isolate its endpoint singularities. To expose these singularities, we introduce $\beta_i=1/\alpha_i$ for $i=1,\ldots,4$, and then $\mathcal U=\mathcal S\prod_i\alpha_i$ and $\mathcal W=(\mathcal Q/4)\prod_i\alpha_i$, where
\begin{equation*}
 \mathcal S=\sum_{i=1}^4\beta_i,\qquad \mathcal Q=\sum_{i<j}\beta_i\beta_j(Z_i-Z_j)^2.
\end{equation*}
By the generalized Cheng--Wu theorem~\cite{WangYang2026}, we may replace the constraint $\delta(1-\sum_i\alpha_i)$ by $\delta(1-\beta_1-\beta_3)$. We use the delta function to integrate out $\beta_3$ and set $\beta_7=\alpha_6+\alpha_7$. This gives
\begin{align}
 X_2={}&-N(\eps)\int_0^\infty\alpha_5\dd\alpha_5\int_0^1\dd\beta_1\,(\beta_1\beta_3)^{-\eps}\nonumber\\
 &\times\int_{\beta_7>\alpha_6}\dd\beta_7\dd\alpha_6\dd\beta_2\dd\beta_4
 \frac{(\beta_2\beta_4)^{-\eps}}{\mathcal S^{2\eps}\mathcal Q^{2-3\eps}},
 \label{supp:fpX}
\end{align}
where all integration variables are positive, $\beta_3=1-\beta_1$ and
\begin{equation}
 N(\eps)=2^{4-6\eps}e^{3\gamma_E\eps}\Gamma(2-3\eps)\Gamma(1+6\eps).
\end{equation}
The polynomial $\mathcal Q$ has the form
\begin{align}
 \mathcal Q={}&\beta_1\beta_3(\alpha_5^2+1-2\alpha_5v_{13})\nonumber\\
 &+\beta_2 f(\alpha_6)+\beta_4 f(\beta_7)+\beta_2\beta_4(\alpha_6-\beta_7)^2,
\end{align}
where
\begin{equation}
 f(t)=t^2-2t(\beta_1\alpha_5v_{12}+\beta_3v_{23})+\beta_1\alpha_5^2+\beta_3.
\end{equation}
The integrand in Eq.~\eqref{supp:fpX} has overlapping singularities at $\alpha_5\to\infty$ and $\beta_1\to0$. To separate them, we introduce a variable change
\begin{equation}
 \beta_5=\frac{\beta_3}{\beta_1\alpha_5^2+\beta_3},\qquad
 \alpha_5^2=\frac{\beta_3(1-\beta_5)}{\beta_1\beta_5}.
\end{equation}
Both $\beta_1$ and $\beta_5$ now range from zero to one. We further perform a rescaling
\begin{equation}
 (\alpha_6,\beta_7)\to\sqrt{\frac{\beta_3}{\beta_5}}(\alpha_6,\beta_7)
\end{equation}
to extract a common factor $\beta_3/\beta_5$ from $\mathcal Q$. The remaining polynomial depends on $\beta_1,\beta_5$ and $v_{ij}$ through the two combinations
\begin{align}
 y_1={}&-v_{12}\sqrt{\beta_1(1-\beta_5)}-v_{23}\sqrt{\beta_3\beta_5},\nonumber\\
 y_2={}&\beta_3(1-\beta_5)+\beta_1\beta_5-2v_{13}\sqrt{\beta_1\beta_3\beta_5(1-\beta_5)}.
 \label{supp:y12}
\end{align}
After these manipulations, we arrive at
\begin{equation}
 X_2=-\frac{N(\eps)}2\int_0^1\frac{\dd\beta_1}{\beta_1^{1+\eps}}
 \int_0^1\frac{\dd\beta_5}{\beta_5^{1+3\eps}}\,\beta_3^{2\eps}\mathcal B_\eps(y_1,y_2),
 \label{eq:X2uv}
\end{equation}
where the inner integral is
\begin{equation}
 \mathcal B_\eps(y_1,y_2)=\int_{\beta_7>\alpha_6}
 \frac{(\beta_2\beta_4)^{-\eps}\dd\beta_7\dd\alpha_6\dd\beta_2\dd\beta_4}
 {\mathcal S^{2\eps}\widetilde{\mathcal Q}^{2-3\eps}},
 \label{supp:Keps}
\end{equation}
with $\mathcal S=1+\beta_2+\beta_4$ and
\begin{equation}
 \widetilde{\mathcal Q}=y_2+\beta_2\phi(\alpha_6)+\beta_4\phi(\beta_7)+\beta_2\beta_4(\alpha_6-\beta_7)^2,
\end{equation}
where $\phi(t)=1+2y_1t+t^2$.

The singular edges $\beta_1=0$ and $\beta_5=0$ both bound the triangle $\beta_1+\beta_5<1$. The reflection $(\beta_1,\beta_5)\to(1-\beta_5,1-\beta_1)$ maps the complementary triangle onto it and leaves $y_1$ and $y_2$ invariant. To exploit this symmetry after subtraction, we introduce the invariant measure
\begin{equation}
 \dd\mu_{15}=\frac{\dd\beta_1}{\beta_1\beta_3}\frac{\dd\beta_5}{\beta_5(1-\beta_5)},
\end{equation}
and define
\begin{equation}
 \widetilde{\mathcal B}_\eps(\beta_1,\beta_5)=\beta_3^{1+\eps}(1-\beta_5)^{1-3\eps}\mathcal B_\eps(y_1,y_2),
\end{equation}
so that we have
\begin{equation}
 X_2=-\frac{N(\eps)}2\int_{[0,1]^2}\dd\mu_{15}
 \Big(\frac{\beta_3}{\beta_1}\Big)^\eps
 \Big(\frac{1-\beta_5}{\beta_5}\Big)^{3\eps}
 \widetilde{\mathcal B}_\eps(\beta_1,\beta_5).
\end{equation}
We now define the subtraction term as
\begin{align}
 X_2^{\rm sub}={}&-\frac{N(\eps)}2\int_{\beta_1+\beta_5<1}\dd\mu_{15}
 \Big(\frac{\beta_3}{\beta_1}\Big)^\eps
 \Big(\frac{1-\beta_5}{\beta_5}\Big)^{3\eps}\nonumber\\
 &\times\big(\widetilde{\mathcal B}_\eps(\beta_1,0)+\widetilde{\mathcal B}_\eps(0,\beta_5)-\widetilde{\mathcal B}_\eps(0,0)\big),
 \label{supp:endX}
\end{align}
where the last term removes the double counting.
In the subtracted integral $X_2-X_2^{\rm sub}$, we can set $\eps=0$ to get the finite term. Using the reflection symmetry, we can unify the integration domains to $\beta_1+\beta_5<1$ by defining
\begin{align}
 \Phi(\beta_1,\beta_5)&=\widetilde{\mathcal B}_0(\beta_1,\beta_5)+\widetilde{\mathcal B}_0(1-\beta_5,1-\beta_1)\nonumber\\
 &=[\beta_3(1-\beta_5)+\beta_1\beta_5]\mathcal B_0(y_1,y_2).
\end{align}
The finite term is then
\begin{align}
 J_0={}&\lim_{\eps\to0}(X_2-X_2^{\rm sub})\nonumber\\
 ={}&-8\int_{\beta_1+\beta_5<1}\dd\mu_{15}\,\big[\Phi(\beta_1,\beta_5)+\Phi(0,0)\nonumber\\
 &\hspace{70pt}-\Phi(\beta_1,0)-\Phi(0,\beta_5)\big],
 \label{supp:moment}
\end{align}
where we have used the fact that $\Phi$ coincides with $\widetilde{\mathcal B}_0$ at $\beta_1=0$ or $\beta_5=0$.

The K3 geometry of the maximal cut in the Letter also emerges from the parameter representation of $J_0$. Since $\widetilde{\mathcal Q}$ is linear in each of $\beta_2$ and $\beta_4$, we can integrate out both parameters at $\eps=0$ to obtain
\begin{multline}
 \mathcal B_0(y_1,y_2)=\int_0^\infty\dd\alpha_6\int_{\alpha_6}^\infty\dd\beta_7\\
 \times\frac1{\phi(\alpha_6)\phi(\beta_7)-y_2(\beta_7-\alpha_6)^2}
 \ln\frac{\phi(\alpha_6)\phi(\beta_7)}{y_2(\beta_7-\alpha_6)^2}.
\end{multline}
We change variables from $\beta_7$ to $\xi$ using
\begin{equation}
 \xi=\alpha_6+\frac{\phi(\alpha_6)}{\beta_7-\alpha_6},\quad
 \phi(\xi)=\frac{\phi(\alpha_6)\phi(\beta_7)}{(\beta_7-\alpha_6)^2}.
\end{equation}
Reversing the integration limits and exchanging the order of integration gives
\begin{equation}
 \mathcal B_0(y_1,y_2)=\int_0^\infty\frac{\dd\xi}{\phi(\xi)-y_2}\ln\frac{\phi(\xi)}{y_2}
 \int_0^\xi\frac{\dd\alpha_6}{\phi(\alpha_6)}.
\end{equation}
The two quadratics $\phi(t)$ and $\phi(t)-y_2$ have roots
\begin{equation}
 a_\pm=-y_1\pm\sqrt{y_1^2-1},\quad
 c_\pm=-y_1\pm\sqrt{y_1^2+y_2-1}.
\end{equation}
Writing the two one-forms in $d\log$ form gives
\begin{equation}
 \mathcal B_0(y_1,y_2)=\frac{1}{4\sqrt{y_1^2-1}\sqrt{y_1^2+y_2-1}}\mathcal W_3(y_1,y_2),
 \label{supp:B0}
\end{equation}
where $\mathcal W_3$ is a weight-three UT integral
\begin{equation}
 \mathcal W_3(y_1,y_2)=\int_0^\infty\mathrm{d}\log\frac{\xi-c_+}{\xi-c_-}\ln\frac{\phi(\xi)}{y_2}
 \int_0^\xi\mathrm{d}\log\frac{\eta-a_+}{\eta-a_-}.
\end{equation}
After clearing a common denominator, the two expressions under the square roots in Eq.~\eqref{supp:B0} become polynomials in $\sqrt{\beta_1/\beta_3}$ and $\sqrt{\beta_5/(1-\beta_5)}$. For generic kinematics, their product defines a double cover that yields a K3 surface upon resolution of singularities.

Mapping $\xi$ and $\eta$ to the unit interval by $t\mapsto t/(t-c_-)$, we evaluate the weight-three integral with \texttt{HyperFLINT}~\cite{GirouxMizeraSalvatori2026} using the \texttt{HyperInt} algorithm~\cite{Panzer2015}. Using the MPL notation of Ref.~\cite{Vollinga:2004sn}, we obtain
\begin{align}
 \mathcal W_3(y_1,y_2)={}&\sum_{\sigma=\pm}\sigma\big[2G(q,r_\sigma,r_\sigma;1)-2G(q,r_\sigma,1;1)\nonumber\\
 &\hspace{24pt}-2G(q,1,r_\sigma;1)-G(q,r_\sigma;1)\ln y_2\big],
 \label{supp:W3}
\end{align}
where
\begin{equation}
 r_\pm=\frac{a_\pm}{a_\pm-c_-},\qquad q=\frac{c_+}{c_+-c_-}.
\end{equation}
For $0<q<1$ the apparent pole is removable since $\phi(c_+)=y_2$. We use the same contour for all MPLs and take limits of the full kernel in Eq.~\eqref{supp:B0} when roots coincide. The remaining two integrations in Eq.~\eqref{supp:moment} can be performed numerically.

Finally, the finite part of $X_2^{\rm sub}$ in Eq.~\eqref{supp:endX} contributes to the $\Delta_w$ functions in Eq.~\eqref{symmetric}. We subtract the corner value on each edge and combine the two added terms with the overlap subtraction. Writing $X_2^{\rm sub}=\sum_{i=1}^3X_2^{\rm sub,i}$, we find
\begin{align}
 X_2^{\rm sub,1}&=\frac{N(\eps)}{6\eps}\int_0^1\frac{\dd\beta_1}{\beta_1^{1-2\eps}}
 \left[\frac{\widetilde{\mathcal B}_\eps(\beta_1,0)}{\beta_3^{1+2\eps}}-\widetilde{\mathcal B}_\eps(0,0)\right],\nonumber\\
 X_2^{\rm sub,2}&=\frac{N(\eps)}{2\eps}\int_0^1\frac{\dd\beta_5}{\beta_5^{1+2\eps}}
 \left[\frac{\widetilde{\mathcal B}_\eps(0,\beta_5)}{(1-\beta_5)^{1-2\eps}}-\widetilde{\mathcal B}_\eps(0,0)\right],\nonumber\\
 X_2^{\rm sub,3}&=-\frac{N(\eps)}{6\eps^2}\widetilde{\mathcal B}_\eps(0,0),
\end{align}
where the last term contains the net corner contribution. For $\widetilde{\mathcal B}_\eps(0,0)=\mathcal B_\eps(0,1)$ we obtain
\begin{align}
 \widetilde{\mathcal B}_\eps(0,0)={}&2\zeta_2+\eps(10\zeta_2-2\zeta_3)\nonumber\\
 &+\eps^2(38\zeta_2-10\zeta_3+16\zeta_4)+\ord(\eps^3).
\end{align}
The subtracted integrals in $X_2^{\rm sub,1}$ and $X_2^{\rm sub,2}$ are finite at $\eps=0$, so we only need to expand them through first order in $\eps$. We first integrate over $\beta_2$, and expand the resulting hypergeometric function with \texttt{HypExp}~\cite{HuberMaitre2006,HuberMaitre2008}. We then perform the remaining integrations with \texttt{HyperFLINT}.

Combining the three terms, we obtain
\begin{align}
 [X_2^{\rm sub}]_0={}&K_0(x_{12},x_{23})\nonumber\\
 ={}&2d_{4,1}(x_{12})+2d_{4,1}(x_{23})\nonumber\\
 &-\tfrac12d_{4,2}(x_{12})-\tfrac32d_{4,2}(x_{23})\nonumber\\
 &-\tfrac{16}{9}[1+(1-3\ln2)^2]\pi^2\nonumber\\
 &-\tfrac{160}{3}(1-3\ln2)\zeta_3-\tfrac{820}{3}\zeta_4,
 \label{supp:K0}
\end{align}
where, in the HPL notation of the Letter,
\begin{align}
 d_{4,1}(x)={}&\frac{32}3\Big[\tfrac14\ell^2(\ell^2+2\pi^2)+6rh_{4,5}+6h_{3,3}\nonumber\\
 &\hspace{22pt}-g_1\ell^2+(1-g_1)(\pi^2-\tfrac92\zeta_3)\Big],\nonumber\\
 d_{4,2}(x)={}&\frac{64}3\Big[\tfrac14\ell^2(\ell^2+2\pi^2)-\tfrac14 h_2^2\nonumber\\
 &\hspace{22pt}-\tfrac12r(\tfrac{\pi^2}3+\ell^2)h_2+\tfrac{20}3rh_{4,5}\nonumber\\
 &\hspace{22pt}+[6(1+\ln2)-\tfrac43g_1]h_{3,3}\nonumber\\
 &\hspace{22pt}-g_1[(\ell^2+\pi^2)(1+\ln2)-5\zeta_3]\nonumber\\
 &\hspace{22pt}+(\tfrac23+\ln2)\pi^2-5\zeta_3\Big].
\end{align}
Both functions vanish at $x=1$. Combining Eqs.~\eqref{supp:moment} and \eqref{supp:K0} gives
\begin{equation}
 [X_2]_0=J_0(x_{12},x_{23},x_{13})+K_0(x_{12},x_{23}).
 \label{eq:X2finite}
\end{equation}
For the numerical evaluation of $J_0$, we provide \texttt{J0/EvaluateJ0.cpp} and \texttt{J0/EvaluateJ0.wl} in the ancillary files. The functions $\Delta_w$ in Eq.~\eqref{symmetric} already include the contribution from $K_0$.

\section{The weight-five contribution to the symmetric tripole}
\label{supp:weightfive}
The weight-five part in $F_{2,2}^{(3)}$ is the same as $F_{2,2,\perp}^{(3)}$ for locally supersymmetric Wilson lines with orthogonal scalar orientations~\cite{partI}. We write it as
\begin{equation*}
 F_{2,2,\perp}^{(3)}=-6\,\Delta_5(x_{12},x_{23},x_{13}).
\end{equation*}
The function $\Delta_5$ can be expanded as
\begin{equation*}
 \Delta_5(x_{12},x_{23},x_{13})=\sum_{a,b,c}r(x_{12})^a r(x_{23})^b r(x_{13})^c B_{abc}.
\end{equation*}
The thirteen coefficients $B_{abc}$ are given in the ancillary file \texttt{TripoleSymmetric.wl} in terms of MPLs.

\section{The elliptic limit of \texorpdfstring{$J_0$}{J0}}
\label{supp:elliptic}
For repeated line 2, subtracting the integrand of Eq.~\eqref{supp:moment} for $J_0$ at $v_{13}=0$ removes the edge terms and isolates the dependence on $R=x_{13}/x_{23}$. Since $v_{23}\sim-1/(2x_{23})$ and $v_{13}\sim-1/(2Rx_{23})$, we rescale $\beta_5\to x_{23}^2\beta_5$ in Eq.~\eqref{supp:y12} and take $x_{23}\to0$ at fixed $x_{12}$ and $R$. This gives
\begin{equation}
 y_1=-v_{12}\sqrt{\beta_1}+\frac{\sqrt{\beta_3\beta_5}}2,\quad
 y_2=\beta_3+\frac{\sqrt{\beta_1\beta_3\beta_5}}R.
\end{equation}
The integration domain becomes $0<\beta_1<1$, $0<\beta_5<\infty$, and $\Phi(\beta_1,\beta_5)\to\beta_3 \mathcal B_0(y_1,y_2)$. Hence
\begin{multline}
 E_0(x_{12},R)=-8\int_0^1\frac{\dd\beta_1}{\beta_1}\int_0^\infty\frac{\dd\beta_5}{\beta_5}\\
 \times[\mathcal B_0(y_1,y_2)-\mathcal B_0(y_1,\beta_3)].
 \label{supp:E0}
\end{multline}
To simplify both square roots in Eq.~\eqref{supp:B0}, we change variables to
\begin{equation}
 \frac{2t_1}{1+t_1^2}=\frac{\sqrt{\beta_1}}{y_1},\quad
 t_2=\frac{\sqrt{y_1^2-1+i0}}{y_1}.
\end{equation}
We choose the region $0<t_1<x_{12}<1$. The two terms in the bracket in Eq.~\eqref{supp:E0} then become
\begin{align}
 \mathcal B_0(y_1,y_2)&=\frac{1+t_1^2}{4y_1^2 t_2w(t_1)}\mathcal W_3(y_1,y_2),\nonumber\\
 \mathcal B_0(y_1,\beta_3)&=\frac{1+t_1^2}{4y_1^2t_2(1-t_1^2)}\mathcal W_3(y_1,\beta_3),
\end{align}
where
\begin{equation}
 w(t_1)^2=(1-t_1^2)^2+\frac{4t_1}R(t_1-x_{12})(t_1-1/x_{12}).
 \label{supp:quartic}
\end{equation}
This elliptic curve is isomorphic to the one in Eq.~\eqref{eq:lightlikeP2}. We choose $w(t_1)>0$. At fixed $t_1$, increasing $\beta_5$ from zero to infinity takes $t_2$ from $i\infty$ through zero to $(1-t_1^2)/(1+t_1^2)$. Including the Jacobian and reversing this contour, we obtain
\begin{align}
 E_0(x_{12},R)={}&8\int_0^{x_{12}}\dd t_1\,
 \frac{(1-t_1^2)(1+t_1^2)}{t_1(t_1-x_{12})(t_1-1/x_{12})}\nonumber\\
 &\times\int_{\frac{1-t_1^2}{1+t_1^2}}^{i\infty}\dd t_2
 \left[\frac{\mathcal W_3(y_1,y_2)}{w(t_1)}-\frac{\mathcal W_3(y_1,\beta_3)}{1-t_1^2}\right],
 \label{supp:E0t}
\end{align}
where
\begin{align}
 y_1&=\frac1{\sqrt{1-t_2^2}},\nonumber\\
 \beta_3&=\frac{(1-t_1^2)^2-(1+t_1^2)^2t_2^2}{(1+t_1^2)^2(1-t_2^2)},\nonumber\\
 y_2&=\frac{w(t_1)^2-(1+t_1^2)^2t_2^2}{(1+t_1^2)^2(1-t_2^2)}.
\end{align}
To perform the integration over $t_2$, we rewrite $\mathcal W_3$ in Eq.~\eqref{supp:W3} in terms of MPLs of argument $t_2$. The letters are all rational in $t_2$, and the integration can be easily done with \texttt{HyperFLINT}~\cite{GirouxMizeraSalvatori2026}. We express the resulting weight-three MPLs as eMPLs on the curve in Eq.~\eqref{supp:quartic} using the Abel map
\begin{equation}
 Z(t_1)=\frac1{\omega_1}\int_{t_1}^{x_{12}}\frac{\dd t}{w(t)},\qquad
 \tau=\frac{\omega_2}{\omega_1},
\end{equation}
where $\omega_1,\omega_2$ are periods of $\dd t/w(t)$ with $\omega_1>0$ and $\operatorname{Im}\tau>0$. The remaining $t_1$ integration prepends one elliptic letter to each iterated integral, giving a result of total weight four,
\begin{equation}
 E_0(x_{12},R)=\sum_{\bm a}C_{\bm a}(x_{12},R)\widetilde\Gamma(\bm a;Z(0),\tau).
\end{equation}
Each entry of the vector $\bm a$ is a linear combination of $\dd Z$ and $g^{(1)}(Z-Z_j,\tau)\,\dd Z$, where $g^{(1)}$ is the Eisenstein--Kronecker kernel and $Z_j$ are the images of the poles in $t_1$ under the Abel map. The coefficient functions $C_{\bm a}$ consist of MPLs and constants of weight $4-|\bm a|$, so that the total weight of $E_0$ is four. We provide $F_1^{(3)}$, $F_{2,\mathrm{comb}}^{(3)}$ and $E_0$ in the single lightlike limit in \texttt{TwoMassive.wl}.

In practice, instead of evaluating individual eMPLs using, e.g., \texttt{GiNaC}~\cite{WaldenWeinzierl2021,DuhrEtAl2027}, it is easier to directly evaluate Eq.~\eqref{supp:E0t} using the method of series expansion~\cite{LeeSmirnovSmirnov2018,Moriello2020,Hidding2021,HiddingUsovitsch2023,ChenEtAl2026}. We provide \texttt{E0/EvaluateE0.cpp} and \texttt{E0/EvaluateE0.wl} in the ancillary files for that purpose.

\section{Cancellation of logarithms and lightlike limits}
\label{supp:limits}

\emph{Single lightlike limit.} We first show that $F_{2,\mathrm{comb}}^{(3)}$ in Eq.~\eqref{eq:Fcomb} is finite when line 3 becomes lightlike. Let $L_{ij}=\ln x_{ij}$. We take $x_{13},x_{23}\to0$ at fixed $x_{12}$ and $x_{13}/x_{23}$. Throughout this section, $\sim$ denotes a small-$x$ expansion retaining all divergent logarithms. We also keep the finite terms needed to derive Eq.~\eqref{eq:F2double}. For the single-angle functions we find
\begin{align}
 g_1(x)&\sim-\ln x,\nonumber\\
 d_3(x)&\sim\tfrac{32}{9}\pi^2\ln x-\tfrac{16}{3}\zeta_3,\nonumber\\
 d_4(x)&\sim\tfrac89\pi^2\ln^2x-\tfrac{16}{3}\zeta_3\ln x+\tfrac{34}{135}\pi^4.
\end{align}
For $i=1,2$ we find
\begin{align}
 J_0(x_{12},x_{i3},x_{j3})\sim{}&-\tfrac{16}3\pi^2L_{i3}^2+\big[32\zeta_3-\tfrac{64}3\pi^2\nonumber\\
 &-\tfrac{32}3\pi^2g_1(x_{12})-6d_3(x_{12})\big]L_{i3},
\end{align}
where $j$ is the other massive line. For $i=3$ we find
\begin{align}
 J_0(x_{13},x_{23},x_{12})\sim{}&-\tfrac{16}3\pi^2(L_{13}+L_{23})^2\nonumber\\
 &-64(\tfrac{\pi^2}3-\zeta_3)(L_{13}+L_{23}).
\end{align}
For each repeated line, these logarithms cancel against those from $\Delta_3$ and $\Delta_4$ in Eq.~\eqref{symmetric}.

It remains to compare the weight-five terms $F_{2,i,\perp}^{(3)}$ with the coincident contributions. When lines 1 and 3 coincide, $x_{12}=x_{23}=x$ and $x_{13}=-1$. For small $x$ we obtain
\begin{equation}
 F_\parallel(x)\sim-\tfrac83\ell\,p_4(\ell)-\tfrac{56}{15}\pi^4\ell,
 \label{supp:Fparallel_small}
\end{equation}
where
\begin{equation}
 \ell=\ln x,\quad p_4(\ell)=\ell^4+2\pi^2\ell^2.
\end{equation}
Expanding the blocks of Sec.~\ref{supp:weightfive} gives
\begin{align}
 \sum_{i=1}^3 F_{2,i,\perp}^{(3)}\sim{}&-\tfrac43\big[L_{13}p_4(L_{13})+L_{23}p_4(L_{23})\big]\nonumber\\
 &-\tfrac{28}{15}\pi^4(L_{13}+L_{23}).
\end{align}
By Eq.~\eqref{supp:Fparallel_small}, these are precisely the divergent terms in $[F_\parallel(x_{13})+F_\parallel(x_{23})]/2$. Since $F_\parallel(x_{12})$ stays finite, all logarithmic divergences cancel in Eq.~\eqref{eq:Fcomb}.

\emph{Double lightlike limit.} To derive $F_0(\rho)$ in Eq.~\eqref{eq:E0double}, we set $t_1=x_{12}t$ and $R=x_{12}/\rho$ in Eq.~\eqref{supp:E0t}. At fixed $\rho>0$, the outer measure tends to $\dd t/[t(1-t)]$ and Eq.~\eqref{supp:quartic} gives
\begin{equation}
 w(x_{12}t)^2\longrightarrow w^2=1+4\rho t(1-t).
\end{equation}
The lower endpoint of the $t_2$ contour tends to unity and $\beta_3\to1$. Thus
\begin{align}
 F_0(\rho)={}&8\int_0^1\frac{\dd t}{t(1-t)}\int_{1\to0\to i\infty}\dd t_2\nonumber\\
 &\times\left[\frac{\mathcal W_3(y_1,y_2)}w-\mathcal W_3(y_1,1)\right],
 \label{supp:F0int}
\end{align}
where $y_1=1/\sqrt{1-t_2^2}$ and $y_2=(w^2-t_2^2)/(1-t_2^2)$. In the second term in Eq.~\eqref{eq:E0double}, we have $R=\rho/x_{12}$, and the same rescaling gives $w\to1$ and $y_2\to1$, so the two terms in the bracket of Eq.~\eqref{supp:F0int} cancel.

After integrating over $t_2$ as in Sec.~\ref{supp:elliptic}, we rationalize the remaining square root by setting
\begin{equation*}
 u=\frac{w-1}{2t},\qquad t=\frac{\rho-u}{\rho+u^2}.
\end{equation*}
The endpoints $t=0,1$ correspond to $u=\rho,0$. Performing the last integration gives
\begin{multline}
 F_0(\rho)=-96\zeta_3\ln(1+\rho)\\
 +16\pi^2\sum_{a=\pm i}\big[\tfrac13 G(a,0;\sqrt\rho)+G(a,-a;\sqrt\rho)\big]\\
 -128\sum_{a=\pm i}\big[G(a,0,0,0;\sqrt\rho)-G(a,-a,0,0;\sqrt\rho)\big].
 \label{supp:F0MPL}
\end{multline}
For repeated line $i$, let $L_i=\ln(x_{ij}x_{ik})$. In the double lightlike limit, including the finite terms, we find
\begin{align}
 J_0(x_{ij},x_{ik},x_{jk})\sim{}&\delta_{i2}F_0(\rho)-\tfrac{16\pi^2}3L_i^2-64(\tfrac{\pi^2}3-\zeta_3)L_i\nonumber\\
 &-\tfrac{128\pi^2}3+128\zeta_3-\tfrac{112\pi^4}{45}.
\end{align}
The small-$x$ expansions above give
\begin{align}
 -6\Delta_3&\sim-\tfrac{64\pi^2}3L_i+64\zeta_3,\nonumber\\
 -6\Delta_4&\sim-\tfrac{16\pi^2}3L_i^2+64\zeta_3 L_i-\tfrac{136\pi^4}{45}.
\end{align}
Together with $-6\Delta_2=-64\pi^2/3$, these terms reproduce Eq.~\eqref{eq:F2double} upon combining with $J_0$.

Keeping only the divergent logarithms at fixed $\rho>0$, we obtain
\begin{align}
 F_{2,i}^{(3)}\sim{}&\tfrac14[F_\parallel(x_{ij})+F_\parallel(x_{ik})]\nonumber\\
 &+\tfrac23L_{ij}[p_4(L_{jk})-p_4(L_{ik})]\nonumber\\
 &+\tfrac23L_{ik}[p_4(L_{jk})-p_4(L_{ij})]\nonumber\\
 &+\tfrac4{15}\pi^4(2L_{jk}-L_{ij}-L_{ik}).
\end{align}
In the sum over $i$, the explicit logarithms in the last three lines cancel, while each $F_\parallel(x_{ij})$ in the first line occurs twice, giving precisely the factor $1/2$ in the subtraction in Eq.~\eqref{eq:Fcomb}.

\emph{Analytic continuation.---} For outgoing Wilson lines we take $\rho=-r_h+i0$. In Eq.~\eqref{supp:F0MPL} we shuffle out trailing zeros before rescaling the MPL argument from $i\sqrt{r_h}$ to $\sqrt{r_h}$. The nonzero letters become $\pm1$ and $\ln\sqrt\rho\to(\ln r_h+i\pi)/2$. For example,
\begin{equation*}
 G(i,0;i\sqrt{r_h})=G(1,0;\sqrt{r_h})+\tfrac{i\pi}{2}G(1;\sqrt{r_h}).
\end{equation*}
For the weight-five terms we first expand the $B_{abc}$ of Sec.~\ref{supp:weightfive} at fixed $\rho>0$. For instance, the letter $-x_{12}x_{23}$ in an MPL of argument $x_{13}$ becomes $-\rho$ upon rescaling the argument to unity. After the cancellation above, we continue $\ln\rho$ to $\ln r_h+i\pi$.

The ancillary file \texttt{OneMassive.wl} gives $F_{h2}^{(3)}$ for $\rho>0$ and its analytic continuation to $\rho=-r_h+i0$ with $0<r_h<1$.

\emph{Triple lightlike limit.---} As $r_h\to0$, every MPL in the continued result starts with a positive power of $r_h$ or $\sqrt{r_h}$, possibly multiplied by logarithms. In particular, the imaginary part vanishes. The only surviving terms are $48\zeta_5+16\pi^2\zeta_3$, giving Eq.~\eqref{eq:Fh2massless}.

\section{Numerical results}
We use $C_A=3$, $T_F=1/2$ and $n_f=5$ in QCD.

\emph{Three massive lines.} At $(x_{12},x_{23},x_{13})=(1/5,1/2,4/5)$ we find
\begin{align*}
 F_1^{(3)}&=-0.064224593212,\\
 F_{2,1}^{(3)}&=333.6066812656,\\
 F_{2,2}^{(3)}&=382.3069999356,\\
 F_{2,3}^{(3)}&=160.6617345576.
\end{align*}

\emph{Single lightlike limit.} Taking line 3 lightlike at fixed $x_{12}=1/5$ and $x_{13}/x_{23}=3/2$, we find
\begin{align*}
 F_1^{(3)}&=-0.608843207526,\\
 F_{2,\mathrm{comb}}^{(3)}&=198.5147322411.
\end{align*}

\emph{Double lightlike limit.} With only line 2 massive, we obtain
\begin{align*}
 F_{h2}^{(3)}(\tfrac14)&=228.5755660552,\\
 F_{h2}^{(3)}(-\tfrac14+i0)&=160.9785518674-28.9011849839\,i.
\end{align*}

\fi
\end{document}